%% file: main.tex
\documentclass[letterpaper]{article}
\usepackage[preprint]{aaai2027}
\usepackage[hyphens]{url}
\usepackage{graphicx}
\usepackage{natbib}
\usepackage{caption}
\usepackage{amsmath, amsthm, amsfonts, amssymb}
\usepackage{mathtools}
\usepackage{thmtools}
\usepackage{thm-restate}

\makeatletter
\@ifundefined{newcounteralias}{}{\renewcommand\thmt@autorefsetup{\@xa\def\csname\thmt@envname autorefname\@xa\endcsname\@xa{\thmt@thmname}}}
\makeatother

\newcommand{\cD}{\mathcal D}
\newcommand{\cC}{\mathcal C}
\newcommand{\cH}{\mathcal H}
\newcommand{\cY}{\mathcal Y}
\newcommand{\cX}{\mathcal X}
\newcommand{\cA}{\mathcal A}
\newcommand{\cS}{\mathcal S}
\newcommand{\eps}{\varepsilon}
\DeclareMathOperator{\poly}{poly}
\DeclareMathOperator{\E}{\mathbb{E}}
\DeclareMathOperator{\corr}{corr}
\providecommand{\SW}{\mathrm{SW}}
\providecommand{\MM}{\mathrm{MM}}

\theoremstyle{plain}
\newtheorem{theorem}{Theorem}
\newtheorem{lemma}{Lemma}
\newtheorem{claim}[lemma]{Claim}
\newtheorem{proposition}[lemma]{Proposition}
\newtheorem{corollary}[lemma]{Corollary}

\theoremstyle{definition}
\newtheorem{definition}{Definition}

\title{Multigroup Max-Min Allocation of Indivisible Items}
\author {
    Jabari Hastings\textsuperscript{\rm 1}\corresponding,
    Sigal Oren\textsuperscript{\rm 2},
    Omer Reingold\textsuperscript{\rm 1}
}
\affiliations {
    \textsuperscript{\rm 1}Stanford University, USA\\
    \textsuperscript{\rm 2}Ben-Gurion University of the Negev, Israel \\
    jabarih@stanford.edu, sigal3@gmail.com, reingold@stanford.edu
}

\begin{document}

\maketitle

\begin{abstract}

We study multigroup max-min allocation of indivisible items, where the objective is to maximize the minimum average utility over a family of arbitrarily intersecting groups of individuals. This formulation goes beyond settings that optimize over all groups of a particular size or over an explicitly listed family. In doing so, we bring the multigroup perspective from prediction to resource allocation.

We show that optimizing over a relevant subfamily, rather than over all groups of a particular size, can yield arbitrarily large improvements in social welfare. Yet, the problem remains NP-hard even under unit-demand valuations. For explicitly represented group families of polynomial size, we show that the ex-ante problem can be formulated as a linear program and that its solution can be rounded to obtain ex-post approximation guarantees. Our main contribution is providing approximation guarantees for implicitly represented, potentially superpolynomial-size group families. At a technical level, handling the superpolynomial-size LP relies on a connection to learning: we show that access to a suitable weak agnostic learner suffices to efficiently compute approximate ex-ante allocations. This connection may be useful for LP approximation beyond the current work.

\end{abstract}

\input{intro}

\input{prelims}

\input{benefits}

\input{special}

\input{learning}

\input{discussion}

\section*{Acknowledgments}
We thank the anonymous AAAI reviewers for their helpful and thorough feedback.
JH and OR were supported by the Simons Foundation Collaboration
on the Theory of Algorithmic Fairness and the Simons Foundation
Investigators Award~17351. SO was supported by BSF Grant No.~2024208 and by a joint NSF--BSF grant (BSF Grant No.~2024785 and NSF Award No.~2513504).

\subsection*{AI Disclosure}
In preparing the original submission, we used OpenAI's GPT-5.6 Sol
to explore ideas and help formalize research directions we proposed.
In revising the paper, we used OpenAI's GPT-6.3 Astra to help clarify
the computational assumptions and running times of the learning
algorithms in Section~\ref{sec:learning} and develop the threshold
decision tree example and its proof in Section~\ref{sec:threshold-trees}.
We also used it to check proofs and references, draft revisions in
response to reviewer feedback, and condense the paper to meet the
page limit. We take full responsibility for the paper.

\bibliography{aaai2027}

\clearpage
\appendix
\input{hardness}

\input{ex-post}

\input{learner}

\end{document}

%% file: intro.tex
\section{Introduction}

Fair allocation studies how a set of items should be distributed among individuals with different preferences. Most research in this area evaluates fairness at the level of individual agents. However, in many real-world allocation settings, it is natural to evaluate fairness at the level of subpopulations. Consider, for example, a school district assigning students to school seats. If some schools are more desirable than others, then some students will inevitably receive better assignments. Still, we would like these assignments to be distributed fairly among students from different neighborhoods, socioeconomic backgrounds, or demographic groups. This consideration has motivated work on group-level notions of fairness in resource allocation, including in school redistricting and school assignment \citep{Procaccia:2024aa,KA:2025aa}. Existing work has generally focused on explicitly specified or highly structured families of subpopulations, such as a fixed collection of groups or all groups of a particular size.

Outside of fair division, a prominent line of work in the machine-learning literature, starting with \cite{Hebert-Johnson:2018aa,Kearns:2018aa}, has adopted a \emph{multigroup} perspective on fairness. This approach seeks to protect every group that is computationally identifiable by a rich class of test functions. The resulting collection may contain arbitrarily intersecting groups and may be too large to enumerate efficiently. Considering such a rich collection helps prevent an outcome from appearing fair across broad categories while concealing poor outcomes at their intersections. For instance, returning to the school-assignment setting, a district might find that students in each neighborhood and demographic group fare well on average, while students at a particular intersection consistently receive poor assignments. Computational identifiability also makes it possible to audit outcomes for adversely affected groups. The multigroup approach can therefore protect subpopulations without requiring them to be listed in advance and can help identify where targeted interventions are needed.

Motivated by this multigroup perspective, we consider the allocation of indivisible items among agents with utility functions over bundles of items; see \citep{Aziz:2022aa} for a survey of fairness notions in this setting. A natural starting point is the widely studied max-min objective, which aims to maximize the utility of the worst-off individual. We extend this to groups and study multigroup max-min allocation. Rather than requiring the protected groups to be explicit, we let $\cC$ be a collection of tests, each identifying a group. Given an allocation $y$, the utility $U_c(y)$ of group $c$ is the average utility of its members, and the objective is to maximize $\min_{c\in\cC} U_c(y)$. The family $\cC$ may be represented explicitly as a list of groups or implicitly through the tests that identify them, in which case it may be too large to enumerate.
We investigate how the choice and representation of $\cC$ shape group and social welfare and what allocation guarantees can be obtained.

\subsection{Contributions}

We study multigroup max-min allocation under two
widely considered valuations: additive, where the valuation of a bundle is the sum of its item values, and unit-demand, where the valuation of a bundle is the maximum of its item values.

We first show that optimizing over a relevant subfamily, rather than all groups of a given size, can yield arbitrarily large improvements in the minimum average utility over that subfamily and social welfare. This separation holds even when the prescribed family omits only a single group, demonstrating that the all-groups objective can be overly conservative
(Proposition~\ref{prop:all-but-one-benefit}).

We show that the decision version of multigroup max-min allocation is strongly NP-complete under unit-demand valuations,
with NP-hardness persisting even for identical valuations and two disjoint groups (Theorem~\ref{thm:multigroup-hardness}).
This motivates the goal of obtaining approximately max-min allocations.

For explicitly represented families of polynomial size, a linear program characterizes the optimal ex-ante value, and its solution can be implemented as a distribution over integral allocations attaining this value in expectation (Theorem~\ref{thm:explicit-ex-ante}). Under a mild assumption on the minimum group size, randomized rounding produces a single feasible allocation in which, with high probability, every group simultaneously receives average utility close to the optimal ex-ante value. For additive valuations, this follows from independent rounding (Proposition~\ref{prop:additive-rounding}). For unit-demand valuations, a matching-preserving dependent rounding scheme gives a similar guarantee (Proposition~\ref{prop:unit-demand-discrepancy-rounding}).

{\em Our main contribution} is a connection between multigroup allocation and weak agnostic learning (Theorem~\ref{thm:learnable-groups-allocation}). When the protected family is represented implicitly, it may contain superpolynomially many groups, making it infeasible to write all group constraints explicitly. We show that a suitable weak agnostic learner can nevertheless identify an approximately violated constraint and thereby serve as an approximate separation oracle.
Intuitively, the learner exploits the correlation between group membership and agents' signed utility gaps (target minus utility).
For our reduction, we require the learner to be proper or, more generally, to satisfy an output-validity condition under which every returned hypothesis induces a valid combination of group constraints. This yields an efficient algorithm for approximate ex-ante optimization over the entire family without enumerating its groups. More broadly, the reduction shows that the ability to audit an allocation for an underperforming group can be converted into the ability to optimize over all protected groups, extending the audit-to-optimize paradigm from multigroup prediction to resource allocation.

\subsection{Related Work}
For individuals with unit-demand valuations, max-min allocation is
the bottleneck assignment problem \citep{Gross:1959aa}.
Under additive
valuations, it is known as max-min fair allocation
\citep{Bezakova:2005aa,Asadpour:2007aa,Chakrabarty:2009aa}.
Its restricted variant is often called the \emph{Santa Claus problem}
\citep{Bansal:2006aa,Feige:2008aa,Asadpour:2012aa,Polacek:2015aa,Cheng:2018aa,Cheng:2019aa,Davies:2020aa}.

Prior work on fair division has compared outcomes across fixed groups using group-level notions of envy \citep{Benabbou:2019aa,Scarlett:2023aa} or asked whether one coalition could benefit by reallocating the goods assigned to another \citep{Conitzer:2019aa}. \citet{Feige:2022aa} also consider intersecting protected groups, but evaluate each group relative to a group-specific fair-share benchmark rather than optimizing the minimum average utility directly.

Group fairness has also been studied in online allocation, school
redistricting, and school assignment. In online refugee assignment,
\citet{Freund:2023aa} study a max-min objective based on average
employment within explicitly specified, disjoint groups of refugees.
Max-min fairness also arises as a special case in the continuous-time
allocation model of \citet{Cayci:2020aa}, who use online learning to
allocate tasks among $k$ given groups. Their offline policy is
asymptotically optimal for utilities of expected reward rates as the
time budget grows. For indivisible items, we characterize the exact
ex-ante optimum for explicit families and use weak agnostic learning
as an approximate separation oracle for implicitly represented
families of overlapping groups.

In school redistricting, \citet{Procaccia:2024aa} study almost
proportional allocations among demographic groups subject to
geographic constraints. Our work is closely related to
\citet{KA:2025aa}, who study school assignment with an explicit
family of potentially overlapping groups and optimize several
fairness objectives, including max-min welfare, using total group
utilities. Their approach obtains its guarantees by adding school
seats, with the required increase depending on the number of groups.
We instead evaluate groups by average utility, thereby normalizing
for differences in group size. Moreover, our allocations remain
feasible for the original instance, without adding seats.

%% file: prelims.tex
\section{Preliminaries}\label{sec:prelims}

We consider an assignment problem involving a set $I$ of agents
and a set $J$ of items. For convenience, we assume that
$|I|=|J|=n$, adding dummy agents or
zero-valued dummy items as necessary.
Each agent $i \in I$ has a valuation function $v_i : 2^{J} \to \mathbb R_{\geq 0}$ that is normalized (i.e., $v_i(\emptyset) = 0$).
We consider two kinds of valuation functions.
\begin{enumerate}
    \item A valuation function $v$ is called \emph{unit-demand} if $v(S) = \max_{j \in S} v(\{j\})$ for every
    nonempty $S \subseteq J$.
    \item A valuation function $v$ is called \emph{additive} if $v(S) = \sum_{j \in S} v(\{j\})$ for every
    $S \subseteq J$.
\end{enumerate}
For ease of exposition, we write $v_{ij} \coloneqq v_i(\{j\})$.

An allocation is represented by a matrix $y=(y_{ij})_{i\in I,j\in J}$, where $y_{ij}=1$ means that agent $i$
receives item $j$.
We let $\cY$ denote the collection of \emph{feasible} integral allocations.
Feasibility requires that each item is assigned
exactly once. Under unit-demand valuations, we may further
assume without loss of generality that each agent receives
at most one item. Indeed, each agent with a nonempty bundle can
retain a favorite item, and the remaining items can
be distributed among empty-handed agents without decreasing
anyone's utility.

For our complexity analysis, we assume that all numerical inputs and
outputs are rational numbers encoded in binary.
We write $L$ for the total input length in bits.

\subsection{Multigroup Max-Min Allocations}
We let $\cC \subseteq \{c:I\to\{0,1\}\}$ be a nonempty family of test functions.
For each $c\in\cC$, let $I_c = \{i\in I : c(i) = 1\}$ denote the \textit{group}
identified by $c$. We assume that $I_c\neq\emptyset$ for every $c\in\cC$
and allow groups to overlap. Each dummy agent $i$ has zero valuation and
satisfies $c(i)=0$ for every $c\in\cC$.
Given an allocation $y$, the utility of agent $i$ is
$u_i(y) \coloneqq \sum_{j\in J} v_{ij}y_{ij}$.
We write $\SW(y)\coloneqq\sum_{i\in I}u_i(y)$ for the social
welfare of $y$.
The utility of a group is the average utility of its members:
\begin{equation}
    U_c(y)
    \coloneqq
    \frac{1}{|I_c|}\sum_{i\in I} c(i) u_i(y).
\end{equation}
For any nonempty family of groups $\cD$, we write
$\MM_{\cD}(y)\coloneqq\min_{c\in\cD}U_c(y)$ for the minimum
average group utility attained by $y$ over $\cD$.
The \emph{multigroup max-min} problem asks for a feasible allocation
$y\in\cY$ maximizing $\MM_{\cC}(y)$. The following integer program
captures this objective.
\begin{subequations}\label{eq:multigroup-program}
\begin{align}
\text{maximize} \quad & \gamma \\
\text{s.t.} \quad
& \sum_{i \in I} c(i) \left(u_i(y)-\gamma\right) \geq 0,
    \quad \forall c \in \cC \label{eq:multigroup-program-group} \\
& \sum_{i \in I} y_{ij} = 1,
    \quad \forall j \in J \label{eq:multigroup-program-item} \\
& y_{ij} \in \{0,1\},
    \quad \forall i \in I, j \in J \label{eq:multigroup-program-integral} \\
& \gamma \geq 0. \label{eq:multigroup-program-nonnegative}
\end{align}
When valuations are unit-demand, we also have the constraint
\begin{equation}
    \sum_{j \in J} y_{ij} \leq 1,
    \quad \forall i \in I. \label{eq:multigroup-program-unit-demand}
\end{equation}
\end{subequations}

We let $P$ denote the set of \emph{feasible fractional
allocations}, consisting of matrices $y\in[0,1]^{I\times J}$
satisfying \eqref{eq:multigroup-program-item} and, under
unit-demand valuations,
\eqref{eq:multigroup-program-unit-demand}.

\paragraph{Hardness Results.}
With additive valuations, protecting exactly the singleton groups of
non-dummy agents recovers max-min fair allocation. This problem is
\textsf{NP}-hard by reduction from \textsc{Subset Sum}
\citep[Section~3]{Bezakova:2005aa}.
For general group families, hardness persists under unit demand.
We prove the next theorem in Appendix~\ref{app:hardness}.

\begin{restatable}{theorem}{propmultigrouphardness}\label{thm:multigroup-hardness}
The decision version of multigroup max-min allocation with unit-demand
valuations is strongly \textsf{NP}-complete.
\textsf{NP}-hardness persists even when all agents have identical
valuations and there are only two disjoint groups.
\end{restatable}

\paragraph{Tractable Special Cases.}
Under unit-demand valuations, the multigroup max-min allocation
problem reduces to maximum-weight assignment \citep{Kuhn:1955aa}
when $\mathcal C$ consists of a single group and to bottleneck
assignment \citep{Gross:1959aa} when $\mathcal C$ consists of
all singletons.
More generally, when $\mathcal C$ consists of all size-$k$
groups, the problem recovers an instance of ordered weighted
average (OWA) optimization \citep{Yager:1988aa}.
In particular, it reduces to maximizing the sum of the $k$ smallest individual utilities, which is known to admit polynomial-time solutions \citep{Gupta:1990aa,Lesca:2019aa,Hastings:2025aa}.

%% file: benefits.tex
\section{Benefits of Multigroup Allocation}
In Section~\ref{sec:prelims}, we observed that, under unit-demand valuations, one can
efficiently optimize the multigroup max-min objective when the family consists of
all sets of a fixed size. In some applications, however, only a subfamily
of these groups may be of interest.
The next proposition shows that omitting even one group can improve both the minimum average utility over the remaining groups and social welfare by arbitrarily large factors.

\begin{proposition}\label{prop:all-but-one-benefit}
For both additive and unit-demand valuations, and for every
$k\geq 3$ and $M>k$, there is an instance with $n=2k$ agents
and $n$ items, and a family $\cC$ obtained by removing one
group from the family $\cH$ of all size-$k$ groups, such that
for any maximizers $y^\cH$ and $y^\cC$ of $\MM_\cH$ and
$\MM_\cC$, respectively,
\[
    \frac{\MM_\cC(y^\cC)}{\MM_\cC(y^\cH)}
    = \frac{M+1}{k}
    \quad\text{and}\quad
    \frac{\SW(y^\cC)}{\SW(y^\cH)}
    \geq \frac{M}{2}.
\]
\end{proposition}

\begin{proof}
    We construct two instances, one additive and one unit-demand,
from the same singleton values. Partition $I$ into
$A=\{a_1,\dots,a_k\}$ and $B=\{b_1,\dots,b_k\}$.
Let $\cH$ consist of all tests $c$ whose group $I_c$ has size $k$.
We obtain $\cC$ by omitting the unique test with $I_c=A$.
For each $i\in[k]$, the table below gives all nonzero singleton
values for items $p_i,q_i$, where $\rho=1/(k-1)$.
\begin{center}
\begin{tabular}{c|cc}
    & $p_i$ & $q_i$ \\ \hline
    $a_i$ & $1$ & $\rho$ \\
    $b_i$ & $M$ & $1$
\end{tabular}
\end{center}

\paragraph{Optimizing over $\cH$.}
We claim that every optimal allocation for $\cH$ assigns $p_i$ to $a_i$ and
$q_i$ to $b_i$ for every $i\in[k]$. To see this, first observe that this
allocation gives every agent utility $1$, and therefore has max-min value $1$.
On the other hand, consider any feasible allocation. For each $i\in[k]$, at
least one of $a_i$ and $b_i$ has utility at most $1$.
Indeed, if $b_i$ receives $p_i$, then the only remaining item that $a_i$
values is $q_i$, which is worth $\rho<1$. If $b_i$ does not receive $p_i$,
then the only item it can receive with positive value is $q_i$, which is worth
$1$. Choosing the agent with smaller utility from each pair gives a group in
$\cH$ with average utility at most $1$. Thus the optimal max-min value over
$\cH$ is exactly $1$.

Since $y^\cH$ is optimal, the group formed by choosing the agent with smaller
utility from each pair has average utility $1$. Thus the smaller utility
in every pair is $1$. Since $\rho<1$, this forces $p_i$ to be assigned to
$a_i$ and $q_i$ to be assigned to $b_i$ for every $i\in[k]$. Thus,
every agent has utility $1$, and
\[
    \MM_\cC(y^\cH)=1, \qquad
    \SW(y^\cH)=2k.
\]

\paragraph{Optimizing over $\cC$.}
Recall that $y^\cC$ is an optimal allocation for $\cC$. We claim that it
assigns $p_i$ to $b_i$ for every $i\in[k]$. First, consider the feasible
allocation that assigns $p_i$ to $b_i$ and $q_i$ to $a_i$. Every agent in $A$
has utility $\rho$, every agent in $B$ has utility $M$, and every group in
$\cC$ contains at least one agent from $B$. This allocation has max-min value
$(M+1)/k$, with equality for any group containing exactly one agent from $B$.
Since $y^\cC$ is optimal,
\begin{equation}\label{eq:yC-lower-bound}
    \MM_\cC(y^\cC)
    \geq
    \frac{M+(k-1)\rho}{k}
    =
    \frac{M+1}{k}.
\end{equation}
If some $b_i$ does not receive $p_i$ under $y^\cC$, then
$u_{b_i}(y^\cC)\leq 1$. Since every agent in $A$ has utility at most
$1+\rho$, a group consisting of $b_i$ and any $k-1$ agents from $A$ has total
utility at most
$
1+(k-1)(1+\rho)
=
k+1
<
M+1,
$
so its average utility is below $(M+1)/k$,
contradicting \eqref{eq:yC-lower-bound}. Therefore, $y^\cC$ assigns $p_i$ to
$b_i$ for every $i\in[k]$.

Each agent in $A$ now has utility at most $\rho$. If some
$b_i$ has utility $M$, then $b_i$ and any $k-1$ agents from
$A$ form a group in $\cC$ of total utility at most
$M+(k-1)\rho=M+1$. Otherwise, valuations are additive and
every $b_i$ also receives $q_i$, leaving all agents in $A$
with zero utility. In this case, any group with exactly one
agent from $B$ has total utility $M+1$.
Thus $\MM_\cC(y^\cC)\leq (M+1)/k$.
This matches the lower bound in \eqref{eq:yC-lower-bound}.
Since each $b_i$ receives $p_i$, we obtain
\[
    \MM_\cC(y^\cC)=\frac{M+1}{k}, \quad
    \SW(y^\cC)\geq kM.
\]
This, with the corresponding values for $y^\cH$, proves the result.
\end{proof}

%% file: special.tex
\section{Allocation for Explicit Group Families}\label{sec:explicit-groups}

In this section, we assume that $\cC$ is given explicitly and
that $|\cC|$ is polynomial in $n$. Thus, we can write out all
the group constraints in \eqref{eq:multigroup-program}.
Since finding an optimal integral allocation
is  \textsf{NP}-hard
(Theorem~\ref{thm:multigroup-hardness}),
we  work
with the standard LP relaxation of \eqref{eq:multigroup-program},
which can be solved in polynomial time.

We seek two kinds of guarantees. An \emph{ex-ante} guarantee
bounds each group's expected utility from below, whereas an
\emph{ex-post} guarantee requires all groups to simultaneously
meet a utility bound in a single realized allocation.

\subsection{Ex-Ante Allocations}\label{sec:ex-ante}

For a distribution $\cD$ over integral allocations, define its ex-ante value
as $\min_{c\in\cC}\E_{Y\sim\cD}[U_c(Y)]$.
Below, we show that the LP optimum is exactly
the optimal ex-ante value.

\begin{theorem}[Ex-ante allocation]\label{thm:explicit-ex-ante}
Let $(\gamma^*,y^*)$ be an optimal solution to the LP relaxation of
\eqref{eq:multigroup-program}.
Then $\gamma^*$ is the optimal ex-ante value over all distributions on
$\cY$, and a randomized polynomial-time algorithm samples an integral
allocation $Y\in\cY$ satisfying
$\E[U_c(Y)]\geq\gamma^*$ for every $c\in\cC$.
\end{theorem}

\begin{proof}
    We construct a randomized algorithm $\cA$ that samples $Y\in\cY$
    with $\E[Y_{ij}]=y^*_{ij}$ for all $i,j$.

    \paragraph{Additive valuations.}
    By \eqref{eq:multigroup-program-item}, $\sum_{i\in I}y^*_{ij}=1$
    for every $j\in J$. For each item $j$, algorithm $\cA$ draws
    exactly one recipient from the distribution $(y^*_{ij})_{i\in I}$,
    independently across items. Thus, $\E[Y_{ij}]=y^*_{ij}$.

    \paragraph{Unit-demand valuations.}
    By \eqref{eq:multigroup-program-item}, all $n$ columns of $y^*$ sum
    to one. The $n$ row sums are at most one by
    \eqref{eq:multigroup-program-unit-demand}, so all must equal one.
    Thus $y^*$ is doubly stochastic, i.e., a fractional perfect matching.
    The Birkhoff--von Neumann decomposition \citep{Lovasz:2009aa} gives
    $y^*=\sum_{k=1}^K\lambda_k M_k$ in polynomial time, where each $M_k$
    is a permutation matrix representing a perfect matching,
    $\lambda_k\geq 0$, and $\sum_{k=1}^K\lambda_k=1$.
    At each step, we find a perfect matching among the positive entries
    and subtract the smallest matched value from each matched entry.
    This eliminates at least one positive entry, so $K\leq n^2$.
    Sampling $Y=M_k$ with probability $\lambda_k$ gives
    $\E[Y_{ij}]=\sum_{k=1}^K\lambda_k(M_k)_{ij}=y^*_{ij}$.

    \paragraph{Ex-ante guarantee.}
    In both cases, we have $u_i(Y)=\sum_{j\in J}v_{ij}Y_{ij}$,
    since under unit-demand valuations each agent receives at
    most one item. Thus, by linearity of expectation, for every
    $c\in\cC$,
    \begin{equation}\label{eq:ex-ante-guarantee}
        \E[U_c(Y)] = U_c(\E[Y]) = U_c(y^*) \geq \gamma^*,
    \end{equation}
    where the inequality follows from \eqref{eq:multigroup-program-group}.

    We now verify optimality. Let $Y$ follow any distribution on $\cY$.
    Since $P$ is convex and contains $\cY$, $\bar y=\E[Y]\in P$.
    By linearity, the ex-ante value of this distribution is
    $\min_{c\in\cC}U_c(\bar y)\leq\gamma^*$.
    By \eqref{eq:ex-ante-guarantee}, $\cA$ attains this bound.

    With $O(n^2)$ variables and $O(n^2+|\cC|)$ constraints, the LP is
    solvable in polynomial time. Sampling requires at most $n$ uniform
    draws from integer ranges of polynomial bit length, so it takes
    polynomial time given such draws and expected polynomial time
    using random bits.
\end{proof}

\subsection{Ex-Post Guarantees}

We now ask when a single allocation can give every group
average utility close to the ex-ante optimum. To this end, we analyze
two rounding schemes for an optimal fractional allocation, one for
each valuation class.

\paragraph{Additive valuations.}
For additive valuations, the independent item rounding of
Theorem~\ref{thm:explicit-ex-ante} also yields an ex-post guarantee.
When item values are bounded and groups are sufficiently large, a
single draw gives every group an average utility of at least
$(1-\delta)\gamma^*$ with high probability.

\begin{restatable}{proposition}{additiverounding}
\label{prop:additive-rounding}
Assume additive valuations with $v_{ij}\in[0,1]$ for all $i,j$, and let
$(\gamma^*,y^*)$ be optimal for the LP relaxation of
\eqref{eq:multigroup-program}. For any
$\delta\in(0,1)$, a randomized polynomial-time rounding scheme produces
$Y\in\cY$ satisfying $U_c(Y)\geq(1-\delta)\gamma^*$ simultaneously for
all $c\in\cC$ with probability at least
$
1-|\cC|\exp\left(
-\frac{\delta^2\gamma^*\min_{c\in\cC}|I_c|}{2}
\right)$.
\end{restatable}

The full proof appears in Appendix~\ref{app:ex-post}.
At a high level, we write the total utility of group $c$ as a sum
of independent contributions, one per item. Each lies in $[0,1]$
since $v_{ij}\in[0,1]$ and each item has a single recipient.
By \eqref{eq:ex-ante-guarantee}, the sum has expectation at least
$|I_c|\gamma^*$. A Chernoff bound followed by a union bound over
all groups gives the result.

For $\eta\in(0,1)$ and
$\gamma^*>0$, the approach succeeds with probability at least $1-\eta$
whenever
$\min_{c\in\cC}|I_c|
    \geq
    \frac{2}{\delta^2\gamma^*}\log\frac{|\cC|}{\eta}$.
Thus, for fixed $\delta$, $\eta$, and $\gamma^*>0$, a minimum group
size logarithmic in the number of groups suffices.

\paragraph{Unit-demand valuations.}
For unit-demand valuations, the allocation must satisfy matching constraints.
Independent item rounding can violate these constraints by assigning
several items to one agent. The next result uses dependent rounding
to obtain a corresponding ex-post guarantee.

\begin{proposition}
\label{prop:unit-demand-discrepancy-rounding}
Assume unit-demand valuations with $v_{ij}\in[0,1]$ for all $i,j$, and let
$(\gamma^*,y^*)$ be optimal for the LP relaxation of
\eqref{eq:multigroup-program}. For every fixed
$\delta\in(0,1)$, a randomized polynomial-time rounding scheme produces
an integral matching $Y\in\cY$ satisfying $U_c(Y)\geq(1-\delta)\gamma^*$
simultaneously for all $c\in\cC$ with probability at least
$
1-|\cC|\exp\left(
-\frac{\delta^3\gamma^*\min_{c\in\cC}|I_c|}{45(3-\delta)}
\right)$.
\end{proposition}

For the same target failure probability $\eta$, and assuming $\gamma^*>0$,
the unit-demand guarantee succeeds with probability at least $1-\eta$
whenever
$\min_{c\in\cC}|I_c|
\ge
\frac{45(3-\delta)}{\delta^3\gamma^*}
\log\frac{|\cC|}{\eta}$.
The extra factor of $\delta^{-1}$ relative to the additive
bound comes from dependent rounding. The scheme scales the marginals
by $1-\rho$, and taking $\rho=\delta/3$ to control this loss introduces
an extra factor of $\delta$ in the exponent.

\begin{proof}
As shown in the proof of Theorem~\ref{thm:explicit-ex-ante},
each row and column of $y^*$ sums to one. Thus $y^*$ is a fractional
perfect matching in the complete bipartite graph on $I$ and $J$.

We use the following specialization of the dependent-rounding
guarantee of \citet[Theorem~1.1]{Chekuri:2011aa}. Given a
fractional matching $x$ and a fixed parameter $\rho\in(0,1/2]$,
their rounding scheme returns a random integral matching $R$
satisfying $\Pr[e\in R]=(1-\rho)x_e$ for all edges $e$.
For edge weights $a_e\in[0,1]$, let
$\mu=(1-\rho)\sum_e a_e x_e$ denote the expected weight of $R$.
Their theorem further guarantees that, for every $\theta\in[0,1]$,
\begin{equation}\label{eq:tail-bound}
\Pr\left[\sum_{e\in R}a_e<(1-\theta)\mu\right]
\leq \exp\left(-\frac{\mu\rho\theta^2}{20}\right).
\end{equation}
Note that this is not a direct application of the standard
Chernoff bound, as the edge indicators need not be independent.
In the dependent-rounding guarantee of \citet{Chekuri:2011aa},
the usual Chernoff exponent $-\mu\theta^2/2$ is scaled by a
factor of $\rho/10$.

Apply this rounding scheme to $x=y^*$ with $\rho=\delta/3$, and let $R$ be
the resulting matching. The matching $R$ may be partial. Since the underlying
bipartite graph is complete and $|I|=|J|$, we can complete $R$ arbitrarily to a
perfect matching allocation $Y$. This completion cannot decrease any utility
because all singleton values are nonnegative.

Fix a group $c\in\cC$. In a matching, its total utility is the sum of
the selected edge weights $a^c_{ij}=c(i)v_{ij}\in[0,1]$. By
\eqref{eq:multigroup-program-group}, its fractional total utility satisfies
\[
M_c=\sum_{i,j}a^c_{ij}y^*_{ij}=|I_c|U_c(y^*)\geq |I_c|\gamma^*.
\]
Set
$
\theta
=1-\frac{1-\delta}{1-\delta/3}
=\frac{2\delta}{3-\delta}.
$
Since $\delta\in(0,1)$, we have $\theta\in[0,1]$, and
$(1-\theta)(1-\delta/3)=1-\delta$.
Applying \eqref{eq:tail-bound} with
$\mu=(1-\delta/3)M_c$ and noting that completing $R$ to $Y$
cannot decrease group utility, we obtain
\[
\begin{aligned}
&\Pr\left[
\sum_{i\in I_c}\sum_{j\in J}v_{ij}Y_{ij}
<
(1-\delta)M_c
\right] \\
&\le
\exp\left(
-\frac{(1-\delta/3)M_c(\delta/3)\theta^2}{20}
\right) \\
&=
\exp\left(
-\frac{\delta^3M_c}{45(3-\delta)}
\right).
\end{aligned}
\]
If $U_c(Y)<(1-\delta)\gamma^*$, then
$|I_c|U_c(Y)<(1-\delta)|I_c|\gamma^*\leq(1-\delta)M_c$. Hence
\[
\Pr\left[U_c(Y)<(1-\delta)\gamma^*\right]
\le
\exp\left(
-\frac{\delta^3|I_c|\gamma^*}{45(3-\delta)}
\right).
\]
Taking a union bound over all groups proves our result.
\end{proof}

%% file: learning.tex
\section{Allocation for Learnable Group Families}\label{sec:learning}

We now consider the setting in which the group family
$\cC$ is specified implicitly. Motivated by the rapidly growing multigroup
fairness literature \citep{Hebert-Johnson:2018aa,Kearns:2018aa}, we seek
to allocate items equitably across subpopulations identifiable by a class
of test functions.
For every agent $i\in I$, let $x_i\in\cX$ be its
\emph{feature vector}, recording the observed attributes
used to determine group membership.
For every $c\in\cC$, write
$h_c:\cX\to\{0,1\}$ for its membership function, so that
$h_c(x_i)=c(i)$.
Let $\cD_n$ denote the empirical distribution of the
feature vectors $x_i$, obtained by drawing an agent $i$ uniformly
from $I$ and observing $x_i$.

The difficulty in applying the LP approach of the
preceding section is that there may now be too many group constraints
to enumerate explicitly. We show that approximate optimization is
nevertheless possible by using a learning algorithm to detect
violations of these constraints.
We adopt a correlation-based notion of weak agnostic
learning similar to formulations in prior work
\citep{Kanade:2009aa,Feldman:2009aa,Gopalan:2023aa}.
For $w\in[-1,1]^n$ and $h:\cX\to[0,1]$, define the
correlation of $h$ with $w$ by
\[
    \corr_w(h)\coloneqq\frac{1}{n}\sum_{i\in I}h(x_i)w_i.
\]
In our application, given a fractional allocation $y$
and a target utility $t$, we set $w_i=t-u_i(y)$, so that
$\corr_w(h_c)>0$ precisely when $U_c(y)<t$.
Intuitively, if
some group indicator has correlation at least $\alpha$ with the given
weights, then a weak agnostic learner will find, with high probability,
a hypothesis with correlation at least $\beta$, where $\beta\leq\alpha$.

\begin{definition}
\label{def:weak-agnostic-learner}
Let $0<\beta\leq\alpha\leq1$ and let $\cH$ be a class of
functions from $\cX$ to $[0,1]$. An
\emph{$(\alpha,\beta)$-weak agnostic learner} for $\cC$ with
hypothesis class $\cH$ under $\cD_n$ is a randomized algorithm that, for every
$w\in[-1,1]^n$ and confidence parameter $\delta\in(0,1)$, satisfies the
following properties:
\begin{enumerate}
    \item Given sample access to $w$, the learner returns either $\perp$
    or a hypothesis $h\in\cH$. Each sample $(x,z)$ is generated
    independently by drawing $i$ uniformly from $I$, setting $x=x_i$,
    and drawing $z\in\{-1,1\}$ with $\E[z\mid i]=w_i$.
    Thus, $\E[zh(x)]=\corr_w(h)$ for every fixed $h$.
    \item If $\corr_w(h_c)\geq\alpha$ for some $c\in\cC$,
    then with probability at least $1-\delta$ the learner returns
    $h\in\cH$ with $\corr_w(h)\geq\beta$.
\end{enumerate}
\end{definition}

We call a weak agnostic learner \emph{efficient} if it runs in time
$\poly(L,1/\alpha,1/\beta,\log(1/\delta))$.
Here $L$ includes the feature vectors.
We say that the learner is \emph{proper} if every hypothesis it returns is
$h_c$ for some $c\in\cC$, and \emph{improper} otherwise.
Properness can be a stringent requirement, and we do not require it. For our
application, we instead impose the following \emph{output-validity
condition}: for every $h\in\cH$, there are nonnegative coefficients
$\{\lambda_c\}_{c\in\cC}$ such that
\begin{equation}\label{eq:population-cone-condition}
    h(x_i)=\sum_{c\in\cC}\lambda_c h_c(x_i)
    \qquad\text{for every }i\in I.
\end{equation}
Proper outputs satisfy \eqref{eq:population-cone-condition},
as do convex combinations of group indicators.
In standard weak agnostic learning, an improper
hypothesis need only achieve the desired correlation. Here, however,
it must also induce a valid group-welfare inequality for
\eqref{eq:multigroup-program}.

Our main result shows that a weak learner satisfying the output-validity
condition suffices to approximately solve the LP
relaxation of \eqref{eq:multigroup-program}.
\begin{restatable}{theorem}{learnablegroupsallocation}
\label{thm:learnable-groups-allocation}
Assume $u_i(y)\in[0,1]$ for every $i$ and $y\in P$. Suppose
$\cC$ admits an efficient $(\alpha,\beta)$-weak agnostic learner under
$\cD_n$ whose hypotheses satisfy \eqref{eq:population-cone-condition}
and can be evaluated exactly in polynomial time on the
realized population. Then, for every $\eps,\delta\in(0,1)$, a randomized
algorithm returns a feasible fractional allocation $y\in P$ that,
with probability at least $1-\delta$, satisfies
\begin{equation}\label{eq:learnable-groups-guarantee}
    U_c(y)
    \geq
    \gamma^*-\eps-\frac{n\alpha}{|I_c|}
    \qquad\text{for every }c\in\cC,
\end{equation}
where $\gamma^*$ is the optimal value of the LP relaxation of
\eqref{eq:multigroup-program}.
The algorithm runs in time
$\poly(L,1/\alpha,1/\beta,\log(1/\eps),\log(1/\delta))$.
\end{restatable}

The utility normalization above can be obtained by a common rescaling of all
valuations. For additive valuations, it is ensured by
$\sum_{j\in J}v_{ij}\leq1$ for every $i$, whereas for unit-demand valuations,
$v_{ij}\leq1$ suffices; all error terms are measured in these normalized units.
For fixed $\alpha$, \eqref{eq:learnable-groups-guarantee}
weakens as $|I_c|$ decreases and is vacuous for $|I_c|\leq n\alpha$.
Smaller groups require a more accurate learner because the same
shortfall yields a smaller correlation.

By the constructions in Section~\ref{sec:ex-ante}, the following ex-ante guarantee immediately follows.

\begin{corollary}
\label{cor:learnable-groups-ex-ante}
Under the assumptions of Theorem~\ref{thm:learnable-groups-allocation},
a randomized algorithm with the same running-time bound
computes, with probability at least $1-\delta$, a distribution over integral allocations $Y\in\cY$
satisfying
$\E[U_c(Y)]
    \geq
    \gamma^*-\eps-\frac{n\alpha}{|I_c|}$
    for every $c\in\cC$.
Sampling takes expected polynomial time.
\end{corollary}

We sketch the proof of Theorem~\ref{thm:learnable-groups-allocation}
in Section~\ref{sec:learning-proof}.

\input{example}

\subsection{Proof of Theorem~\ref{thm:learnable-groups-allocation}}
\label{sec:learning-proof}

A standard approach to solving LPs with
superpolynomially many constraints is to use the ellipsoid method with
a separation oracle. To obtain an approximate separation oracle for
the group constraints \eqref{eq:multigroup-program-group}, we first turn
the weak learner into a \emph{gap auditor}. Whereas the learner has
sample access to $w$, the auditor receives the entire vector and can
therefore check the correlation of any returned hypothesis.

\begin{definition}
\label{def:valid-gap-auditor}
Let $0<\beta\leq\alpha\leq1$.  A \emph{valid
$(\alpha,\beta)$-gap auditor} for $\cC$ over the realized population is a
randomized algorithm that, given $w\in[-1,1]^n$ and
$\delta\in(0,1)$, returns either $\perp$ or a hypothesis
$h:\cX\to[0,1]$ that can be evaluated exactly in polynomial time on
the realized population. The auditor satisfies the following properties.
\begin{enumerate}
    \item If the auditor returns a hypothesis $h$, then
    $h$ satisfies \eqref{eq:population-cone-condition} on the realized
    population and $\corr_w(h)\geq\beta$.
    \item If $\corr_w(h_c)\geq\alpha$ for some $c\in\cC$,
    then with probability at least $1-\delta$ the auditor returns a
    hypothesis.
\end{enumerate}
\end{definition}

We call an auditor \emph{efficient} if it meets the
learner's running-time bound with the encoding of $w$ included in $L$.
The output-validity condition allows us to convert the weak learner into a
valid gap auditor.
\begin{restatable}[Weak learning implies valid gap auditing]
{lemma}{weaklearningimpliesauditing}
\label{lem:learning-implies-auditing}
Suppose the hypotheses of an $(\alpha,\beta)$-weak
agnostic learner for $\cC$ satisfy \eqref{eq:population-cone-condition}
and can be evaluated exactly in polynomial time on the realized
population. Then the learner yields a valid
$(\alpha,\beta)$-gap auditor. If the learner is efficient,
so is the auditor.
\end{restatable}

The auditor computes $\corr_w(h)$ over all $n$ agents and
discards any hypothesis with correlation below $\beta$.
The proof appears in Appendix~\ref{app:learning}.

We now use the auditor to test the group constraints
\eqref{eq:multigroup-program-group}.

\begin{proposition}[Gap auditing gives approximate separation]
\label{prop:gap-auditing-separation}
Suppose $\cC$ admits a valid $(\alpha,\beta)$-gap auditor.
Under the normalization of
Theorem~\ref{thm:learnable-groups-allocation}, for every
$t\in[0,1]$, candidate allocation $y\in P$,
and $\delta\in(0,1)$, the auditor either returns a
hypothesis inducing a valid separating inequality
that $y$ violates by at least $n\beta$, or returns $\perp$.
With probability at least $1-\delta$, a $\perp$ output implies that
\begin{equation}\label{eq:groupwise-approx-feasibility}
    U_c(y)>t-\frac{n\alpha}{|I_c|}
    \qquad\text{for every }c\in\cC.
\end{equation}
\end{proposition}

\begin{proof}
Set $w_i=t-u_i(y)$ for each $i\in I$. By normalization,
$w\in[-1,1]^n$.
If the auditor returns $h$, then by \eqref{eq:population-cone-condition},
every allocation $y'$ feasible at level $t$ satisfies
\[
    \sum_{i\in I}h(x_i)\bigl(u_i(y')-t\bigr)
    =\sum_{c\in\cC}\lambda_c
      \sum_{i\in I}h_c(x_i)\bigl(u_i(y')-t\bigr)
    \geq0.
\]
Thus, the inequality defines a valid cut. At $y'=y$,
$u_i(y)-t=-w_i$, so the left-hand side is
$-n\corr_w(h)\leq -n\beta$. Hence $y$ violates the cut by at least $n\beta$.

By the auditor's second property, except with probability
at most $\delta$, a $\perp$ output implies that for every $c\in\cC$,
\begin{equation*}
    \frac{|I_c|}{n}\bigl(t-U_c(y)\bigr)=\corr_w(h_c)<\alpha.
\end{equation*}
Rearranging gives \eqref{eq:groupwise-approx-feasibility}.
\end{proof}

The loss in \eqref{eq:learnable-groups-guarantee} depends
on $\alpha$ because this threshold determines which shortfalls the auditor
must detect. The parameter $\beta$ determines the minimum cut violation
$n\beta$ and may affect the learner's running time.

\begin{proof}[Proof sketch of Theorem~\ref{thm:learnable-groups-allocation}]
By Lemma~\ref{lem:learning-implies-auditing}, the weak learner yields a valid
gap auditor. For any target $t$, Proposition~\ref{prop:gap-auditing-separation}
turns this auditor into a randomized weak separation procedure that either
returns a valid separating inequality or certifies \eqref{eq:groupwise-approx-feasibility}.

Assuming all auditor calls are correct, the ellipsoid method
\citep{Grotschel:1993aa} either finds an allocation satisfying
\eqref{eq:groupwise-approx-feasibility} or certifies that
$\gamma^*<t+\eps/2$. We binary search over $[0,1]$, raising the lower
endpoint whenever we find such an allocation and lowering the upper
endpoint otherwise. Thus, the upper endpoint remains above
$\gamma^*-\eps/2$. Once the interval has width at most $\eps/2$, the
lower endpoint gives a target $t\geq\gamma^*-\eps$ with an allocation
satisfying \eqref{eq:groupwise-approx-feasibility}.
Distributing the failure probability
across the polynomially many auditor calls and applying a union bound gives the
stated success probability.
The full proof appears in Appendix~\ref{app:learning}.
\end{proof}

%% file: example.tex
\subsection{An Example with Threshold Decision Trees}
\label{sec:threshold-trees}

We now illustrate the applicability of
Theorem~\ref{thm:learnable-groups-allocation} to groups defined by
threshold decision trees. We show that such a family can be
superpolynomial in size and yet admit an efficient proper weak
agnostic learner.

Suppose there are no dummy agents and that the agents have distinct
feature vectors in $\mathbb Q^d$ for fixed $d$. Let $\cX$ consist of
these vectors. A threshold decision tree recursively partitions the
agents by comparing individual attributes to thresholds. Each leaf
either includes all agents reaching it in the group or excludes them.
For $r=\lfloor\log_2 n\rfloor$ and $1\leq s\leq n$, let $\cC$ consist
of all groups of size at least $s$ that can be selected by trees with
at most $2r+2$ leaves.

To see how large $\cC$ can be, take $n\geq 2$ and $s=\lceil n/4\rceil$.
Suppose one attribute orders the agents without ties. A single threshold
split after the first $s$ agents gives the membership sequence
$1,\ldots,1\mid 0,\ldots,0$. Each additional agent can be isolated
in its own leaf using at most two further splits, one on either side.
Thus, we can select the first $s$ agents together with any $r$ others
using at most $2r+2$ leaves. This gives
$\binom{n-s}{r}=n^{\Omega(\log n)}$ distinct groups.

\paragraph{Learning from samples.}
For any $s$, we construct a proper $(\alpha,\alpha/2)$-weak agnostic
learner by maximizing empirical correlation over the groups in $\cC$.
To ensure properness, we must enforce the minimum group size $s$ in the
population. An agent sampled several times contributes repeatedly to
the empirical correlation but counts once toward the group size.

Given $n$, we draw
$m=\lceil32n/\alpha^2\rceil\lceil\log_2(8n/\delta)\rceil$ independent
samples as in Definition~\ref{def:weak-agnostic-learner}. If we observe
fewer than $n$ distinct feature vectors, we return $\perp$. Otherwise,
we have observed every agent and can enforce the size constraint exactly.
We return a group indicator $h$ maximizing the sample mean of $zh(x)$
over all groups in $\cC$.

Consider the event $\mathcal E$ that we observe every agent and that
for every group indicator $h$, the sample mean of $zh(x)$ is within
$\alpha/4$ of $\corr_w(h)$.
The probability of missing any agent is at most $ne^{-m/n}\leq\delta/2$.
By Hoeffding's inequality and a union bound over at most $2^n$ indicators,
the probability that any such mean differs from its expectation by
more than $\alpha/4$ is at most $2^{n+1}e^{-m\alpha^2/32}\leq\delta/2$.
Thus, $\Pr[\mathcal E]\geq 1-\delta$.

On $\mathcal E$, if some group has correlation at least $\alpha$, its
empirical correlation is at least $3\alpha/4$. The empirical maximizer
therefore has correlation at least
$3\alpha/4-\alpha/4=\alpha/2$ in the population, as required.

\paragraph{Finding the best tree.}
To maximize empirical correlation efficiently, we adapt the dynamic
program of \citet[Section~3]{Kobourov:2025aa} to account for both the
number of leaves and the minimum group size. We assign each agent a
weight equal to the sum of its sampled labels. Since a group's weight
is $m$ times its empirical correlation, it suffices to find a tree
selecting a group of maximum weight in $\cC$.

Each path from the root restricts coordinates to intervals, so each node
corresponds to an axis-aligned box. For each box and each pair $(\ell,q)$,
we compute the maximum weight attainable by selecting exactly $q$ agents
with at most $\ell$ leaves. A leaf selects all agents in its box or
none. For an internal node, we consider every split between consecutive
distinct values of each attribute. We distribute $\ell$ and $q$ between
the children in all possible ways and retain the largest sum of their
optimal weights.

At the root, we set $\ell=2r+2$ and maximize over $q\geq s$.
The resulting tree selects a group in $\cC$, so its indicator satisfies
\eqref{eq:population-cone-condition}
and can be evaluated exactly with at most $2r+1$
threshold comparisons.
With two endpoints per coordinate, there are $O(n^{2d})$ boxes and
polynomially many choices per box. Thus the learner runs in time
$\poly(L,1/\alpha,\log(1/\delta))$.

Applying Theorem~\ref{thm:learnable-groups-allocation} with
$s=\lceil n/4\rceil$, we obtain an additive loss of at most
$\eps+4\alpha$ in \eqref{eq:learnable-groups-guarantee}.
Even for $s=1$, taking $\alpha=\tau/n$
limits the loss to $\eps+\tau$ with polynomial dependence on $n$ and
$1/\tau$ for $0<\tau<1$.

%% file: discussion.tex
\section{Discussion}
This work brings the multigroup perspective to resource allocation by allowing the protected family to be rich, arbitrarily overlapping, and potentially too large to enumerate. Such richness is important because fairness guarantees for a small set of broad groups can conceal poor outcomes at their intersections or for other computationally identifiable subpopulations.
For explicitly listed families, we attain the ex-ante optimum
and, under conditions on group sizes and item values, obtain simultaneous
ex-post guarantees. For implicit families admitting a suitable weak
learner, we obtain an approximate ex-ante guarantee.
Our results suggest that similarly rich group families merit further study across fair allocation beyond max-min welfare. A central question is which other fairness objectives and allocation settings admit efficient guarantees for such implicitly represented families.

Proposition~\ref{prop:all-but-one-benefit} shows that even one additional protected group can force a very different allocation and cause arbitrarily large losses in both social welfare and the welfare of the groups one actually wishes to protect. Thus, expanding the protected family is not automatically desirable. The family should be sufficiently rich to capture the subpopulations one wishes to protect, but should not include arbitrary collections merely because they are mathematically available. The theory does not determine which groups ought to matter; that remains a normative and application-dependent choice.

At a technical level, our approach to handling potentially superpolynomial-size linear programs relies on extending the `audit-to-optimize' paradigm from multigroup prediction to the setting of fair division. While the optimization-from-separation framework for rational polytopes is a standard tool, our contribution demonstrates that access to a suitable weak agnostic learner provides the required approximate separation oracle for implicit group constraints. This structural connection—deploying learning algorithms to navigate exponential constraints in resource allocation—may prove useful for LP approximation beyond the current work.

An important open question is whether the learning requirement can be relaxed. Our reduction currently requires proper outputs or, more generally, an output-validity condition ensuring that the learner's hypothesis induces a valid nonnegative combination of group constraints. It would be interesting to determine whether such a requirement could be relaxed and to characterize the families of populations for which our notion could be efficiently obtained.

%% file: hardness.tex
\section{Hardness of Multigroup Max-Min Allocation}\label{app:hardness}
In Section~\ref{sec:prelims}, we already discussed that finding a multigroup max-min allocation is computationally hard when valuations are additive. Here, we discuss the problem's complexity in the setting where valuations are unit-demand.
To that end, we state the decision version of the problem.

\begin{quote}
\textbf{Problem:} \textsc{Multigroup Max-Min Allocation} \\
\textbf{Input:} A set of agents $I$, a set of items $J$, valuations
$(v_i)_{i\in I}$, a finite family of groups $\cC \subseteq \{c:I\to\{0,1\}\}$,
and a rational threshold $\gamma \geq 0$. \\
\textbf{Output:} YES if there exists a feasible integral allocation
$y\in\cY$ such that
\[
    U_c(y)\ge \gamma \qquad \forall c\in\cC,
\]
and NO otherwise.
\end{quote}
Below, we show that \textsf{NP}-hardness persists when valuations are unit-demand.
\propmultigrouphardness*

\begin{proof}
Membership in \textsf{NP} is immediate: given an integral allocation $y$, we can compute
$U_c(y)$ for every explicitly represented group $c\in\cC$ and verify whether
$U_c(y)\ge \gamma$.

In the following two claims, we provide reductions that establish hardness for the general case and the restricted version where there are only two groups.

\begin{claim}\label{claim:strong-hardness}
The decision version of multigroup max-min allocation with unit-demand
valuations is strongly \textsf{NP}-hard, even when all agents have identical
valuations and the groups are disjoint.
\end{claim}

\begin{proof}
We reduce from the restricted version of \textsc{3-Partition}, which is
strongly \textsf{NP}-complete~\cite{Garey:1979aa}. The problem is defined
as follows.

\begin{quote}
\textbf{Problem:} \textsc{3-Partition} \\
\textbf{Input:} A multi-set $\cS=\{s_1,\dots,s_{3m}\}$ of positive integers and
an integer $B$ such that
\[
    \sum_{j=1}^{3m} s_j = mB
    \quad\text{and}\quad
    \frac{B}{4} < s_j < \frac{B}{2}
    \quad \forall j \in [3m].
\]
\textbf{Output:} YES if $\cS$ can be partitioned into triples
$S_1,\dots,S_m$ such that $\sum_{s_j\in S_r}s_j=B$ for every $r\in[m]$, and NO
otherwise.
\end{quote}

Given such an instance, we construct a multigroup max-min allocation instance
with $3m$ agents and $3m$ items. For every agent $i$ and item $j$, set the
singleton value $v_{ij}=s_j$, and let each agent have the corresponding
unit-demand valuation
\[
    v_i(T)=\max_{j\in T} v_{ij}
    \qquad \forall \emptyset\neq T\subseteq J,
\]
with $v_i(\emptyset)=0$.
Thus all agents have identical unit-demand valuations. We partition the agents
into $m$ disjoint groups of size three (so,
$G_r=\{3r-2,3r-1,3r\}$ for $r\in[m]$). Let
$\cC=\{c_1,c_2,\dots,c_m\}$ be the corresponding group indicators and set the
threshold to $\gamma=B/3$. Since $|I|=|J|$, every feasible unit-demand
allocation assigns exactly one item to each agent.

\paragraph{Establishing Hardness.}
Suppose first that the \textsc{3-Partition} instance is a YES instance. Then
there is a partition of the items into triples $S_1,\dots,S_m$ such that each
triple has total value $B$. Assign the items in $S_r$ bijectively to the agents
in group $G_r$.
For each group $G_r$, the total utility received by the group is $B$, and hence
its average utility is $B/3=\gamma$. Therefore the constructed multigroup
max-min instance is also a YES instance.

Conversely, suppose there is a feasible allocation $y$ such that
$U_{c_r}(y)\ge \gamma$ for every $r\in[m]$. Let
\[
    A_r = \sum_{i\in G_r} u_i(y)
\]
denote the total utility received by group $G_r$. Since $|G_r|=3$ and
$U_{c_r}(y)\ge B/3$, we have $A_r\ge B$ for every $r$. On the other hand, every
item is allocated exactly once and every agent receives exactly one item, so the
total utility over all groups is
\[
    \sum_{r=1}^m A_r = \sum_{j=1}^{3m} s_j = mB.
\]
It follows that $A_r=B$ for every group $G_r$. Now let $S_r$ be the set of items assigned to agents in $G_r$. The sets
$S_1,\dots,S_m$ partition the items, and each has total value $B$. Moreover,
because each group has three agents and each agent receives exactly one item,
each $S_r$ contains exactly three items. Hence the sets $S_1,\dots,S_m$ form a
valid 3-partition.

Having shown the polynomial-time reduction, the desired hardness result follows.
\end{proof}

\begin{claim}\label{claim:two-group-hardness}
The decision version of multigroup max-min allocation with unit-demand
valuations is \textsf{NP}-hard even when all agents have identical valuations
and there are only two disjoint groups.
\end{claim}

\begin{proof}
We reduce from the classic \textsc{Partition} problem, which is weakly
\textsf{NP}-complete~\cite{Garey:1979aa}. The problem is defined as
follows.

\begin{quote}
\textbf{Problem:} \textsc{Partition} \\
\textbf{Input:} A multi-set $\cS=\{s_1,\dots,s_n\}$ of positive integers. \\
\textbf{Output:} YES if $\cS$ can be partitioned into two sets $S_1$ and $S_2$
such that $\sum_{s_j\in S_1}s_j = \sum_{s_j\in S_2}s_j$,
and NO otherwise.
\end{quote}

Given such an instance, let $S=\sum_{j=1}^n s_j$. We construct a multigroup
max-min allocation instance with $2n$ agents and $2n$ items. The first $n$ items
correspond to the elements of $\cS$, and the remaining $n$ items are dummy items.
For every agent $i$ and item $j$, set
\[
    v_{ij} =
    \begin{cases}
        s_j, & j \leq n,\\
        0, & j > n.
    \end{cases}
\]
and let each agent have the corresponding unit-demand valuation, with
$v_i(\emptyset)=0$. Thus all agents have identical unit-demand valuations. We
define two disjoint groups of size $n$:
\[
    G_1=\{1,\dots,n\},
    \qquad
    G_2=\{n+1,\dots,2n\},
\]
and let $\cC=\{c_1,c_2\}$ be the corresponding group indicators. Finally, set
the threshold to $\gamma=S/(2n)$. Since $|I|=|J|$, every feasible unit-demand
allocation assigns exactly one item to each agent.

\paragraph{Establishing Hardness.}
Suppose first that the \textsc{Partition} instance is a YES instance. Assign the
items corresponding to $S_1$ bijectively to agents in group $G_1$ and the items
corresponding to $S_2$ bijectively to agents in group $G_2$. Assign the dummy
items to the remaining agents. Since each group receives total utility $S/2$,
each group has average utility $S/(2n)=\gamma$. Therefore the constructed
multigroup max-min instance is also a YES instance.

Conversely, suppose there is a feasible allocation $y$ such that
$U_{c_r}(y)\ge \gamma$ for $r\in\{1,2\}$. Let
\[
    A_r = \sum_{i\in G_r} u_i(y)
\]
denote the total utility received by group $G_r$. Since $|G_r|=n$ and
$U_{c_r}(y)\ge S/(2n)$, we have $A_r\ge S/2$ for both groups. On the other hand,
every item is allocated exactly once, every agent receives exactly one item, and
dummy items have value zero, so
\[
    A_1 + A_2 = \sum_{j=1}^n s_j = S.
\]
It follows that $A_1=A_2=S/2$. Let $T_r$ be the set of non-dummy items assigned
to agents in group $G_r$. Because each item is assigned exactly once, the sets
$T_1$ and $T_2$ partition the non-dummy items, and each has total value $S/2$.
Thus they define a valid partition of $\cS$.

Having shown the polynomial-time reduction, the desired hardness result follows.
\end{proof}

Putting it all together, we observe that strong \textsf{NP}-hardness follows from
Claim~\ref{claim:strong-hardness}, and the two-group hardness statement follows from
Claim~\ref{claim:two-group-hardness}. This completes the proof.
\end{proof}

%% file: ex-post.tex
\section{Missing Proof from Section \ref{sec:explicit-groups}}\label{app:ex-post}
\additiverounding*

\begin{proof}
For each item $j$, draw exactly one recipient from the distribution
$(y^*_{ij})_{i\in I}$, independently across items. Each column sums to one
by \eqref{eq:multigroup-program-item}. Let $Y_{ij}$ indicate whether
agent $i$ receives item $j$.
For each group $c\in\cC$, write
\[
Z_c = U_c(Y)
= \frac{1}{|I_c|}\sum_{i\in I_c}\sum_{j\in J} v_{ij}Y_{ij}
\]
for the realized average utility of the group, and let
$T_c=|I_c|Z_c$ be the realized total utility of the group. By marginal
preservation and the LP constraint for group $c$,
\[
\E[T_c]
= \sum_{i\in I_c}\sum_{j\in J} v_{ij}y^*_{ij}
\ge |I_c|\gamma^*.
\]

Next, we decompose the total group utility by item:
\[
T_c = \sum_{j\in J} T_{c,j},
\qquad
T_{c,j} = \sum_{i\in I_c} v_{ij}Y_{ij}.
\]
The random variables $\{T_{c,j}\}_{j\in J}$ are independent because the items
are rounded independently. Moreover, each $T_{c,j}$ lies in $[0,1]$: item $j$
is assigned to exactly one agent, and all singleton values satisfy
$v_{ij}\in[0,1]$. Therefore the multiplicative Chernoff-Hoeffding lower-tail
bound gives

\begin{align*}
\Pr\bigl[T_c < (1-\delta)\E[T_c]\bigr]
&\le
\exp\left(-\frac{\delta^2\E[T_c]}{2}\right) \\
&\le
\exp\left(-\frac{\delta^2 |I_c|\gamma^*}{2}\right).
\end{align*}
Since $\E[T_c]\ge |I_c|\gamma^*$, the event
$Z_c<(1-\delta)\gamma^*$ is equivalent to
$T_c<(1-\delta)|I_c|\gamma^*$, which is contained in the event
$T_c<(1-\delta)\E[T_c]$. Hence
\[
\Pr[Z_c < (1-\delta)\gamma^*]
\le
\exp\left(-\frac{\delta^2 |I_c|\gamma^*}{2}\right).
\]

Finally, taking a union bound over the groups in $\cC$,
the probability that some group in $\cC$
receives average utility below $(1-\delta)\gamma^*$ is at most
$|\cC|\exp\left(
-\frac{\delta^2\gamma^*\min_{c\in\cC}|I_c|}{2}
\right).$

\end{proof}

%% file: learner.tex
\section{Missing Proofs from Section \ref{sec:learning}}\label{app:learning}
\weaklearningimpliesauditing*
\begin{proof}
Run the learner. If it returns a hypothesis $h$, compute
$\corr_w(h)$ over all $n$ agents. Return $h$ if this value is at least
$\beta$, and return $\perp$ in all other cases.
The output-validity assumption and the correlation
check together establish the first property.
If $\corr_w(h_c)\geq\alpha$ for some $c\in\cC$, then
with probability at least $1-\delta$ the learner returns a hypothesis
$h$ with $\corr_w(h)\geq\beta$. This hypothesis passes the check,
establishing the second property.

For an efficient learner and rational $w$, we can
simulate sample access using fair bits. Give the learner failure budget
$\delta/2$ and let $S\geq1$ be a polynomial bound on its sample count.
Each sample uses two uniform integer draws,
one to select $i$ and one to generate $z$ with
$\Pr[z=1\mid i]=(1+w_i)/2$. For a range of size $m$, draw
$\lceil\log_2 m\rceil$ bits and retry if the resulting integer is
at least $m$. Return $\perp$ if any draw fails
$\lceil\log_2(4S/\delta)\rceil$ times. Each trial succeeds with
probability at least $1/2$, so the probability of any timeout is at
most $\delta/2$ by a union bound over $2S$ draws. The simulation
agrees with exact sampling until a timeout, giving total failure
probability at most $\delta$.
\end{proof}

\learnablegroupsallocation*

The proof of the theorem above will rely on the following lemma,
which establishes a feasibility guarantee.
\begin{lemma}
\label{lem:fixed-target-feasibility}
Suppose $\cC$ admits an efficient valid $(\alpha,\beta)$-gap auditor.
Assume the normalization of
Theorem~\ref{thm:learnable-groups-allocation} and define
\[
    K_t=\{y\in P:U_c(y)\geq t\text{ for every }c\in\cC\}.
\]
For every $t\in[0,1]$ and $\eta,\delta\in(0,1)$, there is a randomized
procedure that returns either an allocation $y\in P$ or
\textsc{fail}. With probability at least $1-\delta$, every returned allocation
satisfies
\begin{equation}\label{eq:fixed-target-guarantee}
    U_c(y)>t-\frac{n\alpha}{|I_c|}
    \qquad\text{for every }c\in\cC,
\end{equation}
and, if $K_{t+\eta}\neq\emptyset$, the procedure returns an allocation rather
than \textsc{fail}.
The procedure runs in time
$\poly(L,1/\alpha,1/\beta,\log(1/\eta),\log(1/\delta))$.
\end{lemma}

\begin{proof}
We first define the procedure. Run the ellipsoid feasibility method in the
lower-dimensional space determined by the equality constraints of $P$. At a
candidate $y$, first separate any violated explicit constraint of $P$. If
$y\in P$, call the gap auditor and apply
Proposition~\ref{prop:gap-auditing-separation}. When the auditor returns a
hypothesis, use the resulting valid separating inequality as a cut. When it
returns $\perp$, return $y$. If a violated inequality is
constant on the affine hull of $P$, return \textsc{fail} since $K_t$
is empty. If no such point is found after
$E$ iterations, as specified below, return \textsc{fail}.

This gives a weak separation procedure rather than an exact separation oracle.
Indeed, a returned hypothesis gives a valid cut for $K_t$, but a $\perp$ output
certifies only the approximate guarantee
\eqref{eq:fixed-target-guarantee}, not membership in $K_t$. Consequently, any
allocation returned by the procedure satisfies the first conclusion of the
lemma, except when the auditor fails.
It remains to show that the procedure does not return \textsc{fail} when
$K_{t+\eta}\neq\emptyset$.

Fix $y^+\in K_{t+\eta}$, set $\lambda=\eta/4$, and define
\[
    \bar y_{ij}=(1-\lambda)y^+_{ij}+\frac{\lambda}{n}
    \qquad\text{for every }i\in I,\ j\in J.
\]
Since group utilities lie in $[0,1]$, $K_{t+\eta}\neq\emptyset$ implies
$t+\eta\leq1$, and
\[
    U_c(\bar y)
    \geq(1-\lambda)(t+\eta)
    \geq t+\frac{3\eta}{4}
    \qquad\text{for every }c\in\cC.
\]
Moreover, every coordinate of $\bar y$ is at least
$\lambda/n=\eta/(4n)$. Thus, the mixture both moves away from the boundary of
the explicit allocation polytope and retains positive slack in every group
constraint at level $t$.

Because the allocation equalities make $P$ lower-dimensional, we only consider
perturbations $z$ that preserve them. In particular, we have
$\sum_{i\in I}z_{ij}=0$ for every $j\in J$.
In the unit-demand setting, the item equalities give total mass $n$; since each
of the $n$ agent-capacity constraints is at most one, all are tight. We
therefore additionally require $\sum_{j\in J}z_{ij}=0$ for every $i\in I$.
For any such perturbation, normalization gives
\[
    |U_c(\bar y+z)-U_c(\bar y)|
    \leq n\|z\|_\infty.
\]
Hence, if $\|z\|_\infty\leq\eta/(8n)$, then $\bar y+z$ remains in $P$ and satisfies
every group constraint at level $t$.

To count iterations, eliminate the last row and, under
unit demand, also the last column using the allocation equalities.
Each eliminated entry of $z$ is a signed sum of at most $n^2$ free
entries. By Cauchy--Schwarz, $\|z\|_\infty$ is at most $n$ times the
Euclidean norm of the free entries. Thus in these coordinates $K_t$
contains a ball of radius $r=\eta/(8n^2)$ and lies in the ball of
radius $n$ about the origin.

In dimension $2\leq D\leq n^2$, we may shift each
violated inequality to pass through the current center while retaining
$K_t$. Each such step of the finite-precision central-cut ellipsoid
method reduces the volume to at most $\exp(-1/(5D))$ times its
previous value \citep[Section~3.2]{Grotschel:1993aa}. Starting with
the outer ball, $E=5n^4\lceil\log_2(n/r)\rceil$ cuts would leave
less volume than the inner ball occupies. Hence the procedure must
return an allocation before then. In dimension one use bisection,
and in dimension zero test the unique point directly.

The method uses rational centers of polynomial bit length,
so the same holds for the weights $w_i=t-u_i(y)$. Under our encoding
convention, exact polynomial-time evaluation yields rational values
$h(x_i)$ of polynomial bit length. Hence the cut coefficients
$h(x_i)v_{ij}$ and right-hand side $t\sum_i h(x_i)$ also have
polynomial bit length.
At each auditor call, use fresh randomness and failure probability $\delta/E$.
Conditioned on the preceding calls, this bounds the probability of
an erroneous certificate, so a union bound gives the claim.
\end{proof}

\begin{proof}[Proof of Theorem~\ref{thm:learnable-groups-allocation}]
Together, Lemmas~\ref{lem:learning-implies-auditing} and
\ref{lem:fixed-target-feasibility} give a one-sided target test: it returns an
approximately feasible allocation, while \textsc{fail} implies
$K_{t+\eta}=\emptyset$ on the success event. Since $\gamma^*$ is unknown, we
binary search over $t$.

Set $\eta=\eps/2$ and
maintain an interval $[\ell,u]\subseteq[0,1]$, initially $[0,1]$, together
with a feasible allocation associated with $\ell$. Initially, use the uniform
allocation $y^0$ for $\ell=0$. At each step, apply
Lemma~\ref{lem:fixed-target-feasibility} at the midpoint
$t=(\ell+u)/2$. If the procedure returns an allocation, set $\ell=t$ and
record that allocation. If it returns \textsc{fail}, set $u=t$. Continue until
$u-\ell\leq\eta$.

On the joint success event, a \textsc{fail} output at target $t$ implies
$K_{t+\eta}=\emptyset$, and hence $t>\gamma^*-\eta$. It follows throughout
the search that $u>\gamma^*-\eta$.
At termination, we have
\[
    \ell\geq u-\eta>\gamma^*-2\eta=\gamma^*-\eps.
\]

We now combine this lower bound on $\ell$ with the guarantee of
Lemma~\ref{lem:fixed-target-feasibility}.
Let $y$ be the allocation recorded at target $\ell$. Every recorded pair
$(\ell,y)$ satisfies
\[
    U_c(y)>\ell-\frac{n\alpha}{|I_c|}
    \qquad\text{for every }c\in\cC:
\]
this holds initially because utilities are nonnegative, and thereafter by
Lemma~\ref{lem:fixed-target-feasibility}. Consequently,
\[
    U_c(y)
    >
    \gamma^*-\eps-\frac{n\alpha}{|I_c|}
    \qquad\text{for every }c\in\cC,
\]
which implies \eqref{eq:learnable-groups-guarantee}, as desired.

The binary search makes $B=\lceil\log_2(2/\eps)\rceil$
target tests. Giving each test failure probability $\delta/B$ yields
joint success probability at least $1-\delta$. With $\eta=\eps/2$,
each test takes at most $E=O(n^4\log(2n/\eps))$ iterations.
Thus we make at most $BE$ learner calls, each with failure budget
$\delta/(2BE)$, and at most $nBE$ evaluations to check their outputs.
Including sample generation and the ellipsoid updates, the total
running time is $\poly(L,1/\alpha,1/\beta,\log(1/\eps),\log(1/\delta))$.
\end{proof}